\documentclass[a4paper,UKenglish,cleveref,autoref,thm-restate,oldauthorstyle]{lipics-v2021}

\usepackage{amsmath,amssymb,amsthm}

\usepackage{xspace}
\usepackage{tabularx}
\usepackage{booktabs}
\usepackage{dsfont}
\allowdisplaybreaks[1]

\makeatletter
\newcommand{\DeclareMathActive}[2]{%
  \expandafter\edef\csname keep@#1@code\endcsname{\mathchar\the\mathcode`#1 }
  \begingroup\lccode`~=`#1\relax
  \lowercase{\endgroup\def~}{#2}%
  \AtBeginDocument{\mathcode`#1="8000}%
}
\newcommand{\std}[1]{\csname keep@#1@code\endcsname}
\patchcmd{\newmcodes@}{\mathcode`\-\relax}{\std@minuscode\relax}{}{\ddt}
\AtBeginDocument{\edef\std@minuscode{\the\mathcode`-}}

\DeclareMathActive{O}{\operatorname{\std{O}}}
\DeclareMathActive{o}{\@ifnextchar{(}{\operatorname{\std{o}}}{\std{o}}}
\makeatother

\usepackage{listings}
\newcommand{\ProtName}[1]{{\normalfont\textsc{#1}}}

\newcommand{\compn}{\ProtName{ComputeN}\xspace}
\newcommand{\lbc}{\ProtName{LoadBalanceCont}\xspace}
\newcommand{\bc}{\ProtName{Broadcast-Alarm}\xspace}

\newcommand{\clb}{\ensuremath{c_{\text{lb}}}}       

\DeclareMathOperator{\rnd}{rnd}

\usepackage{graphicx}
\usepackage{caption}
\hideLIPIcs

\title{Counting in Dynamic Networks via Load Balancing}
\titlerunning{Counting in Dynamic Networks via Load Balancing}

\author{Petra Berenbrink}
  {University of Hamburg, Germany}
  {petra.berenbrink@uni-hamburg.de}
  {https://orcid.org/0000-0002-6930-3259}{}
\author{Robert Elsässer}
 {University of Salzburg, Austria}
 {robert.elsaesser@plus.ac.at}
 {https://orcid.org/0000-0002-5766-8103}{}
\author{Tom Friedetzky}
  {Durham University, United Kingdom}
  {tom.friedetzky@durham.ac.uk}
  {https://orcid.org/0000-0002-1299-5514}{}
\author{Thorsten Götte}
  {University of Hamburg, Germany}
  {thorsten.goette@uni-hamburg.de}
  {https://orcid.org/0000-0001-9798-6993}{}
\author{Lukas Rasmus Hintze}
  {University of Hamburg, Germany}
  {lukas.rasmus.hintze@uni-hamburg.de}
  {https://orcid.org/0009-0006-8348-4638}{}
\author{Dominik Kaaser}
 {Hamburg University of Technology, Germany}
 {dominik.kaaser@tuhh.de}
 {https://orcid.org/0000-0002-2083-7145}{}
\authorrunning{Berenbrink, Elsässer, Friedetzky, Götte, Hintze, Kaaser}

\begin{document}
\nolinenumbers

\maketitle

\begin{abstract}
We give a deterministic protocol for exact counting by local broadcast in an anonymous dynamic network with $n$ nodes and a unique leader. An adaptive adversary may change the undirected graph each round, provided that the union of any $\mathcal{T}$ consecutive graphs is connected. Nodes know $\mathcal{T}$ and need no upper bound on $n$ or the maximum degree. All nodes halt simultaneously with the exact count in $O(\mathcal{T}n^3\log n)$ rounds, using $O(\log n+\log\mathcal{T})$ bits per message and per node of working memory.

We adapt Methodical Counting [Journal of the ACM, 2020] to test whether $n<2k$ for estimates $k=2,4,8,\ldots$. For each $k$, the leader starts with zero tokens and all others with $B=\Theta(\mathcal{T}k^6)$ tokens. During load balancing, nodes of degree greater than $2k$ reset their counts to $B$. A node with $x$ tokens has a shortfall of $B-x$. Although resets can increase the total shortfall, we show that the sum of the $2k$ largest shortfalls starts at $B$ and never increases. After balancing, nodes with a shortfall of at most $B/(2k)$ raise an alarm. By the pigeonhole principle, at most $2k-1$ nodes have a larger shortfall. Thus, if $k\leq n/2$, at least $n-2k+1$ nodes raise an alarm, and all nodes learn of it within $(2k-1)\mathcal{T}$ broadcast rounds. If $n<2k$, no alarm is raised. A second balancing pass starts with $B$ tokens at the leader and zero elsewhere. Each node with final count $x$ rounds $B/x$ to the nearest integer to obtain $n$.

For $\mathcal{T}=1$, we improve the $\widetilde{O}(n^{5+\epsilon})$ round bound of Methodical Counting for fixed $\epsilon>0$, using $O(\log n)$ bits per message and per node of working memory. We come within a logarithmic factor of the state-of-the-art $O(n^3)$ round bound of Di Luna and Viglietta [Distributed Computing, 2025] for logarithmic messages while using exponentially less working memory.
\end{abstract}

\newcommand{\GPP}{\textsc{Graph-PP}(G)}

\section{Introduction}
In an anonymous dynamic network, nodes have no unique identifiers and communicate by local broadcast on a graph that an adversary may change in every round. In the \emph{counting} problem, each node must determine the total number $n$ of nodes.

Counting is a fundamental problem in distributed computing. Many distributed algorithms assume that the nodes know $n$ or a good upper bound on it, for example to decide how many rounds a broadcast or an aggregation needs to reach all nodes, to turn averages into sums, or to know when a computation can safely stop. In anonymous dynamic networks this knowledge is particularly valuable, because nodes cannot use identifiers to detect that information has reached everybody. Without an upper bound on $n$, a node can therefore never be sure that it has heard from all other nodes. An exact count lets every node terminate with a definite answer, and it makes the running time of subsequent protocols explicit.

Deterministic counting is impossible without some way to break symmetry. Already in static anonymous networks with local broadcast, counting cannot be solved without a leader~\cite{MichailCS13}. On a cycle without a leader, for instance, all nodes start in the same state and receive identical messages in every round, so no node can distinguish cycles of different lengths. We therefore consider networks with a unique leader, which is the standard assumption in this line of work~\cite{MichailCS13,DBLP:journals/jacm/KowalskiM20,DiLunaV22,DiLunaV25}.

Several algorithms already solve counting with a leader in polynomial time. The Methodical Counting algorithm of Kowalski and Mosteiro~\cite{KowalskiM18,DBLP:journals/jacm/KowalskiM20} combines mass distribution with an estimate of $n$ that is increased step by step. To check a candidate count in a step, the leader collects load over several balancing phases. The history-tree algorithms of Di Luna and Viglietta~\cite{DiLunaV22,DiLunaV25} are faster, but they build and transmit a rich data structure that encodes the whole history of the execution.

In our protocol \compn, each node stores a token count, the current estimate $k$, and a constant number of flags and counters. If the leader starts with $B$ tokens and every node ends up with a share close enough to $B/n$, each node can recover $n$ by dividing $B$ by its share and rounding. The difficulty is choosing $B$ and the number of balancing rounds without knowing $n$ or the maximum degree. The nodes try $k=2,4,8,\ldots$, using a local threshold and an alarm broadcast to decide whether $n<2k$. For $n\geq2$, the first accepted estimate satisfies $k\leq n<2k$. This estimate determines both $B$ and the duration of the final pass.

The analysis is equally short. It combines a known convergence bound for averaging on time-varying graphs~\cite{NedicOOT09} with a simple potential argument: the sum of the $2k$ largest shortfalls from the token cap never increases, even when nodes of high degree reset their counts. This suffices to show that wrong estimates are always detected and that correct ones are always accepted. Despite its simplicity, \compn terminates in $O(\mathcal{T}n^3\log n)$ rounds with $O(\log n+\log\mathcal{T})$-bit messages and working memory, which improves the running time of Methodical Counting and its restricted variant with logarithmic messages~\cite{DBLP:journals/jacm/KowalskiM20,KowalskiM26}.

\subsection{Model and Results}\label{sec:model}

The system evolves in synchronous rounds $t=0,1,2,\ldots$ on a fixed set $V$ of $n$ nodes.
In each round $t$, an adversary chooses the communication graph as a simple undirected graph $G(t)=(V,E(t))$.
The adversary is adaptive: it has complete knowledge of the protocol, all nodes' internal states, and all messages sent up to the current round.
For an integer $\mathcal{T}\geq1$, we call $\mathcal{G}=(G(t))_{t\geq0}$ \emph{$\mathcal{T}$-connected} if, for every starting round $r\geq0$, the union graph $\left(V,\bigcup_{t=r}^{r+\mathcal{T}-1}E(t)\right)$ is connected.
We assume that the sequence of graphs generated by the adversary is $\mathcal{T}$-connected.
Apart from this requirement, the adversary may change the graph arbitrarily from round to round. In particular, a single graph $G(t)$ may be disconnected when $\mathcal{T}>1$, and node degrees are not bounded.

Nodes do not have unique identifiers. There is a unique designated leader $\ell\in V$, and all other nodes start in the same initial state.
All nodes start in round $0$ and know the connectivity bound $\mathcal{T}$. Neither $n$ nor an upper bound on the maximum degree is given to the nodes.
The goal is for all nodes to determine the total number of nodes $n=|V|$.

Nodes communicate by \emph{local broadcast}: in each round, every node sends the same message to all of its current neighbors in $G(t)$. It cannot address individual neighbors and does not know their identities.
It receives one message from each current neighbor, including repeated values, and learns its current degree only upon receipt.
The messages received in a round are available as input and may be read one at a time in arbitrary order. A node's working memory comprises its stored state and the temporary space it uses to process this input.
Communication and memory follow the model of Kowalski and Mosteiro~\cite{KowalskiM26}: nodes know $\mathcal{T}$, learn their degree only upon receipt, and process the received messages in small batches, aggregating them in their working memory instead of storing all of them. As there, we bound both the message size and the working memory of every node.

Deterministic counting requires some way to break symmetry. For example, on a static cycle without a leader, all nodes start in the same state. In every round each receives two identical messages, so its state is the same on cycles of every length. It cannot determine the cycle length.
In this paper, we present the deterministic counting protocol \compn and prove the following theorem about it.
\begin{restatable}{theorem}{maincountingtheorem}\label{withleader}
Let $\mathcal{G}$ be an adversarial dynamic $\mathcal{T}$-connected graph on $n$ nodes with a unique leader $\ell$, and suppose all nodes know $\mathcal{T}$. Then \compn is a \emph{terminating} counting algorithm, that is, every node eventually halts and outputs the exact network size $n$. All nodes halt within $O(\mathcal{T}\,n^3\log n)$ rounds, using $O(\log n+\log\mathcal{T})$ bits per message and per node of working memory.
\end{restatable}
In the asymptotic resource bounds we take $\log n$ to be at least one, so the bounds also cover the singleton network.

For $\mathcal{T}=1$, Di Luna and Viglietta~\cite{DiLunaV25}
give an $O(Dn^2)$ round bound for their bounded-message history-tree
construction, parametrized by an upper bound $D$ on the dynamic
diameter, the worst-case time for a broadcast to reach all nodes.
For $D=O(\log n)$, their bound is $O(n^2\log n)$ rounds.

For $\mathcal{T}=1$, Theorem~\ref{withleader} gives a running time of $O(n^3\log n)$ rounds. This is within a logarithmic factor of the history-tree algorithm with bounded message size but polynomial working memory of Di Luna and Viglietta~\cite{DiLunaV25}, and it improves the $O(n^5\log^2 n)$ rounds of Methodical Counting~\cite{DBLP:journals/jacm/KowalskiM20}.
The algorithm of~\cite{DiLunaV25} constructs history trees and transmits them piece by piece over $O(\log n)$-bit messages. In \compn, by contrast, every node only maintains its token count, a constant number of flags and counters, and the estimate $k$, so not only the messages but also the working memory of every node have $O(\log n+\log\mathcal{T})$ bits. During load balancing a node broadcasts its count and updates it using the received counts. A threshold test detects estimates that are too small and propagates an alarm.
The analysis combines the convergence of load balancing on dynamic graphs (Lemma~\ref{lem:lemma2}) with a counting argument that bounds how many nodes can remain without an alarm (Lemma~\ref{lem:unsuccessful-phases}).
Table~\ref{tab:comparison} compares \compn with  counting algorithms that use a unique leader.

\begin{table}[t]
\caption{Terminating counting with a unique leader. For~\cite{KowalskiM26}, the bound for known $\mathcal{T}$ is the one stated for their all-to-all communication algorithm, which begins with Restricted Methodical Counting, and assumes no lower bound on the isoperimetric number. The message size of~\cite{DiLunaV25} is $O(\log n)$ when $\mathcal{T}$ is polynomial in $n$.}
\label{tab:comparison}

\centering
\scriptsize
\setlength{\tabcolsep}{3pt}
\begin{tabularx}{\textwidth}{Xllll}
\toprule
Algorithm & Rounds, $\mathcal{T}=1$  & Rounds, known $\mathcal{T}$  & Message size & Memory\\
\midrule
Meth.\ Counting~\cite{DBLP:journals/jacm/KowalskiM20} & $O(n^5\log^2 n)$ & -- & polynomial & polynomial\\
Restr.\ Meth.\ Count.~\cite{KowalskiM26} & $\widetilde O(n^{5+\epsilon})$ & $\widetilde O(n^{3+2\mathcal{T}(1+\epsilon)})$ & $O(\log n)$ & $O(\log n)$\\
History trees~\cite{DiLunaV22,DiLunaV26Optimal} & $3n-2$ & $\mathcal{T}(3n-2)$ & polynomial & polynomial\\
History trees~\cite{DiLunaV25} & $O(n^3)$ & $O(\mathcal{T}n^3)$ & $O(\log n)$ & $\Omega(n^2\log n)$\\
\compn (this paper) & $O(n^3\log n)$ & $O(\mathcal{T}n^3\log n)$ & $O(\log n\!+\!\log\mathcal{T})$ & $O(\log n\!+\!\log\mathcal{T})$\\
\bottomrule
\end{tabularx}
\end{table}

\subsection{Related Work}

\subparagraph{Counting in dynamic networks.}
Counting in anonymous dynamic networks was introduced by Michail, Chatzigiannakis, and Spirakis~\cite{MichailCS13}.
They show that, already in static anonymous networks with local broadcast, counting cannot be solved without a leader.
For $1$-connected dynamic networks, they solve only a weaker problem: a leader that knows an upper bound $\Delta$ on the maximum degree computes an upper bound on $n$, not $n$ itself, and this upper bound can be as large as $\Delta^n$ in the worst case.

A sequence of papers then used mass-distribution (load balancing) techniques. Most assume additional knowledge such as a bound on the maximum degree or on $n$. Some have exponential or even double-exponential running times, and others are only \emph{stabilizing} (see, e.g., \cite{DiLunaBBC14,ChakrabortyMM18}). An algorithm stabilizes if, from some round on, every node outputs the correct count and never changes its output again. In contrast to a terminating algorithm, the nodes cannot detect when this round has been reached.
Kowalski and Mosteiro~\cite{KowalskiM18,DBLP:journals/jacm/KowalskiM20} gave the first deterministic polynomial-time counting algorithm with a unique leader and no prior knowledge of the network size or degrees. Their Methodical Counting algorithm runs in $O(n^5\log^2 n)$ rounds.
It is based on mass distribution, with an estimate of $n$ that is increased step by step and an alarm mechanism that detects wrong estimates. Kowalski and Mosteiro bound the number of nodes whose load stays below an alarm threshold~\cite[Lemma~4]{KowalskiM18}. We use their idea and a similar resetting technique. Our proof bounds the sum of the $2k$ largest shortfalls from the token cap, even when resets increase the total shortfall. In Methodical Counting the leader collects load over several balancing phases to check the candidate count. In \compn the first sub-phase only needs to decide whether $n<2k$. The final balancing pass then lets each node compute $n$ locally. We explain the differences between the two algorithms in more detail in Section~\ref{sec:conclusions}.
Their later Methodical Multi-Counting algorithm takes $O(n^{4+\epsilon}\log^3 n/s)$ rounds and polynomial working memory for any fixed $\epsilon>0$ when the number $s$ of distinguished nodes is known and $1\leq s<n$. They also gave randomized guarantees for leaderless networks~\cite{KowalskiM22}. Their all-to-all communication algorithm begins with Restricted Methodical Counting, which counts the nodes using logarithmic message size and working memory for a fixed, known connectivity window~\cite{KowalskiM26}. For one leader and $\mathcal{T}=1$, its round bound is $\widetilde O(n^{5+\epsilon})$ for any fixed $\epsilon>0$ when no lower bound on the network's isoperimetric number is supplied (cf.\ \cite{DiLunaV25}). Under the same assumptions, \compn takes $O(n^3\log n)$ rounds with logarithmic message size and working memory.

Di Luna and Viglietta~\cite{DiLunaV22} introduced history trees and showed that counting, and in fact every function that is deterministically computable in this model, can be computed in $3n$ rounds when a leader is present; they also prove a lower bound of roughly $2n$ rounds for counting.
The approach was extended to leaderless and multi-leader networks and to networks that may be temporarily disconnected~\cite{DiLunaV23,DiLunaV26Optimal}. In a recent preprint, Di Luna and Viglietta~\cite{DiLunaV26Directed} give a terminating counting algorithm that takes $2n-1$ rounds with a unique leader and $n>1$, even when each round's graph is directed and strongly connected. In the directed model each node learns its outdegree after broadcasting in that round.
In these algorithms, every node stores its history tree, which grows with the number of rounds, and sends it to its neighbors. Hence they need substantial memory and message sizes.

With bounded message size of $O(\log n)$ bits, a unique leader, and $1$-connected graphs, Di Luna and Viglietta~\cite{DiLunaV25} compute any computable function of the multiset of $O(\log n)$-bit inputs in $O(n^3)$ rounds with $O(\log n)$-bit messages. For known $\mathcal{T}$, they simulate one such round per block by repeating each broadcast and storing the messages received during the block, giving $O(\mathcal{T}n^3)$ rounds~\cite{DiLunaV25}. Their messages encode edge multiplicities in the simulated graph. In our simple-graph model a block contains at most $\mathcal{T}\binom{n}{2}$ edge occurrences, so these multiplicities fit in $O(\log n)$ bits whenever $\mathcal{T}$ is polynomial in $n$. Even for $\mathcal{T}=1$, the explicit virtual history tree can occupy
$\Omega(n^2\log n)$ bits per node.\footnote{Use a path with the leader
at an endpoint in the rounds that start virtual levels and a clique
in all other rounds. Each level separates one more vertex from the
path suffix. The first $\lfloor n/2\rfloor$ levels coincide for paths
on $n$ and $n+1$ vertices, so the leader cannot yet terminate. Each node
therefore stores $\Theta(n^2)$ tree nodes with distinct integer IDs.}
For $\mathcal{T}=1$, \compn matches the $O(\log n)$ message-size bound
and uses $O(\log n)$ bits of working memory per node.
With one-bit broadcasts and $1$-connected graphs, Blanc, Di Luna, and Viglietta~\cite{BlancDiLunaV26} give a counting algorithm that stabilizes in $O(n^3\log^2 n)$ rounds using polynomial working memory. With a known upper bound $U$ on $n$, their algorithm can be made terminating in the same number of $O(n^3\log^2 n+U)$ rounds.

\subparagraph{Counting in population protocols.}
In the population model, $n$ anonymous agents interact in pairs. In each step a random scheduler picks a pair of agents, either uniformly among all pairs or as an edge of a fixed interaction graph, and the two agents update their states jointly as a function of both states. Time is measured either as \emph{sequential time}, i.e., the number of interactions, or as \emph{parallel time}, i.e., the number of interactions divided by $n$. Memory is measured in the number of states per agent.
In both models, anonymous agents must determine $n$ by local communication, and a leader or base station can help them detect termination. The random scheduler in population protocols leads to running time guarantees in expectation or with high probability.
Counting has been studied extensively in this model; see the survey of Doty and Eftekhari~\cite{DBLP:journals/tcs/DotyE21} for an overview.
Aspnes, Beauquier, Burman, and Sohier~\cite{AspnesBBS16} give an exact counting protocol with a distinguished base station and one bit of memory per mobile agent. It needs $O(n\log n)$ expected parallel time, i.e., $O(n^2\log n)$ expected sequential time, which is optimal among protocols with two states per mobile agent whose count is a nondecreasing lower bound on $n$. Without a base station, but with more states per agent, counting is possible much faster.
Doty, Eftekhari, Michail, Spirakis, and Theofilatos~\cite{DotyEMST18} give the first leaderless uniform protocol for exact counting in sublinear time. With high probability it converges in $O(\log n\log\log n)$ parallel time, i.e., $O(n\log n\log\log n)$ sequential time, and uses $O(n^{60})$ states.
Berenbrink, Kaaser, and Radzik~\cite{BerenbrinkKR19} give a protocol that, with high probability, stabilizes to the exact count in $O(n\log n)$ sequential time, i.e., $O(\log n)$ parallel time, and uses $\tilde O(n)$ states. This time bound is optimal. They also give a protocol that computes $\lfloor\log n\rfloor$ or $\lceil\log n\rceil$ with high probability. Both protocols have stable versions that give a correct result with probability one using an additional factor of $O(\log n)$ in the number of states.
Doty and Eftekhari~\cite{DBLP:conf/podc/DotyE19} show that a uniform protocol for any task that needs more than constant time cannot terminate, even with probability bounded away from $0$, if infinitely many initial configurations are dense (as when all agents start in the same state). With a leader, their size estimation protocol can be made terminating with high probability.

Closest to our approach, Berenbrink, Els{\"a}sser, Friedetzky, G{\"o}tte, Hintze, and Kaaser~\cite{BerenbrinkEtAlDISC26} study counting in population protocols on arbitrary connected interaction graphs.
With a unique leader, their protocol computes the exact size with $\tilde O(n)$ states in $O(B(G)\log^2 n + L(G)\log n)$ sequential time with high probability, where $B(G)$ and $L(G)$ are the broadcast time and the load balancing time of the graph; they also give a leaderless approximation of $\log n$ and impossibility results for termination.
Like \compn, this protocol relies on load balancing; our setting differs in that the topology is chosen by an adversary in every round and the algorithm is deterministic.

\subparagraph{Load balancing in dynamic graphs.}
Nedi{\'c}, Olshevsky, Ozdaglar, and Tsitsiklis~\cite{NedicOOT09} analyze distributed averaging with doubly stochastic matrices on time-varying graphs whose unions over windows of bounded length are connected, and bound the decrease of the squared deviation from the average. We use their bound in Lemma~\ref{lem:lemma2}.
Our analysis is also in the spirit of Avin, Kouck{\'y}, and Lotker~\cite{AvinKL08}, who analyze lazy random walks on evolving graphs chosen by an oblivious adversary and exhibit exponential cover times for simple random walks.

\section{Description of our Protocol}

At a high level, \compn (see Listing~\ref{alg:ComputeN}) works in two steps. First, it approximates $n$ within a constant factor using a variant of \ProtName{MethodicalCounting}~\cite{DBLP:journals/jacm/KowalskiM20}.
It then sharpens this approximation to the exact value of $n$. This step follows the counting approach of Berenbrink et al.~\cite{BerenbrinkEtAlDISC26,BerenbrinkKR19}.
To find the required estimate, the process is divided into phases with successive candidate values $k=2,4,8,\ldots$. Each phase has two sub-phases. The first tests whether $n<2k$. If $n\geq2k$, all nodes reject the estimate, wait through the second sub-phase and double $k$. If $n<2k$, all nodes accept the estimate and use the second sub-phase for exact counting. For $n=1$, the initial estimate $k=2$ is already accepted.
\begin{lstlisting}[float=tbp, caption={Protocol \compn\ at node $v$}, label={alg:ComputeN}, firstnumber=1]
$k\gets2$
$\textsc{ApproxN}\gets\textsc{False}$
do { /* phase starts in round $T_k$ */
    $\textsc{Alarm}\gets\textsc{False}$
    $x_v\gets0$ if $v=\ell$, and $B_k$ otherwise
    $\lbc(4k,t_k,B_k)$
    $\textsc{Alarm}\gets(x_v\geq B_k-B_k/(2k))$ $\label{line:sendalarm}$
    $\bc(t_k)$
    if $\textsc{Alarm}$ then {
        wait $t_k$ synchronous rounds
        $k\gets2k$ $\label{line:recvalarm}$
    } else $\textsc{ApproxN}\gets\textsc{True}$
} while($\textbf{not}$ $\textsc{ApproxN}$) $\label{line:approxdone}$

/* second sub-phase starts in round $T_k+2t_k$ */
$x_v\gets B_k$ if $v=\ell$, and $0$ otherwise
$\lbc(4k,t_k,B_k)$ $\label{line:finallb}$
output $\rnd(B_k/x_v)$ and terminate
\end{lstlisting}

The nodes use their synchronized clocks to determine the start and end of each phase. For each candidate value $k$, the phase starts in round $T_k$ and ends after round $T_{2k}-1$ (see Equation~\eqref{eq:phase-start} below). Fix an integer $\clb\geq32$ and for each $k$ define the auxiliary value
\begin{equation}\label{eq:balancing-time}
t_k=\left\lceil\mathcal{T} \cdot \clb\cdot(2k)^3\log_2(2k)\right\rceil.
\end{equation}
The phase with parameter $k$ has length $3t_k$. Its first sub-phase lasts $2t_k$ rounds and its second lasts $t_k$ rounds. Thus, the first phase starts at $T_2=0$, and $T_{2k}=T_k+3t_k$. Equivalently,
\begin{equation}\label{eq:phase-start}
T_k=3\left(\sum_{j=1}^{\log_2 k}t_{2^j}-t_k\right)  \in O(\mathcal{T}\,k^3 \log k).
\end{equation}

Both sub-phases use load balancing as a subroutine. A node of degree $d_v$ could divide its tokens among its neighbors if it knew $d_v$ before sending. In our model it learns this degree only after receiving the messages in that round.
We therefore use a common denominator in the procedure $\lbc(\eta,r,B)$, following the mass-distribution approach of~\cite{KowalskiM18}. We round the resulting counts to integers as described below.
The procedure runs for $r$ synchronous rounds, using an averaging parameter $\eta\geq2$ and a token cap $B\geq1$. Let $x_v(t)$ be the token count of node $v$ at the beginning of round $t$ (where rounds of the procedure are numbered from $0$).
In each round, every node first sends its current count to all its neighbors. Write $M$ for the multiset of counts it receives, one from each neighbor, with repeated values included. The node processes these counts one at a time. As long as at most $\eta/2$ counts have arrived, it keeps their number and their sum. As soon as the number exceeds $\eta/2$, it knows that it must reset and can ignore the remaining counts. The number of messages in the round is $|M|=d_v(t)$.

A node now distinguishes between two cases:
If $|M|\leq\eta/2$, the node adapts its count by giving weight $1/\eta$ to each received count and weight $1-|M|/\eta$ to its own count. One can think of dividing every count into $\eta$ equal fractional shares. For each neighbor, the node replaces one share of its own count by one share of that neighbor's count, and keeps all remaining shares of its own count. Since there are at most $\eta/2$ neighbors, at least half of the weight remains on the node's own count. These shares describe the local calculation; the messages themselves contain only integer counts.
The node rounds the resulting average upward to the next integer, leaving an already integral average unchanged.
If $|M|>\eta/2$, the node instead sets its count to $B$.

\begin{lstlisting}[float=t, caption={Procedure $\lbc(\eta,r,B)$ at node $v$}, label={alg:LoadBalanceCont}, firstnumber=1]
repeat $r$ synchronous rounds {
    $x\gets x_v$
    broadcast $x$ to all current neighbors
    $m\gets0$, $s\gets0$
    for each count $z$ received in this round {
        $m\gets\min\{m+1,\lfloor\eta/2\rfloor+1\}$
        if $m\leq\eta/2$ then $s\gets s+z$
    }
    if $m\leq\eta/2$ then
        $x_{\mathrm{new}}\gets\left\lceil((\eta-m)x+s)/\eta\right\rceil$
    else
        $x_{\mathrm{new}}\gets B$
    end if
    $x_v\gets x_{\mathrm{new}}$ /* at the end of the round */
}
return $x_v$
\end{lstlisting}

We can now describe the two sub-phases for each value $k$.

\subparagraph{First sub-phase.} At round $T_k$, every nonleader $v\in V\setminus\{\ell\}$ creates $B_k=256\clb\mathcal{T}k^6$ tokens, and the leader starts with zero tokens. These counts replace any tokens from the previous phase. The nodes then call $\lbc(4k,t_k,B_k)$ to balance the tokens for $t_k$ rounds.
After the $t_k$ steps of balancing, a node raises an alarm message if it has at least $B_k-B_k/(2k)$ tokens.
To see the reason for this threshold, think of the leader as starting with $B_k$ missing tokens. If the counts were perfectly balanced without resets or rounding, every node would be short of the cap by $B_k/n$. A shortfall of at most $B_k/(2k)$ is therefore evidence that $k$ may be too small.

During the next $t_k$ rounds the nodes call $\bc(t_k)$. In each round every node broadcasts its alarm bit, and a node receiving a true bit sets its own bit to true. A true bit stays true for the rest of the phase. A node with a true bit at the end rejects the estimate, waits through the second sub-phase, and then doubles $k$. A node with a false bit accepts the estimate and proceeds to exact counting. We show below that every node makes the same decision.

\subparagraph{Second sub-phase.}
If no alarm is raised, the nodes enter the second sub-phase at round $T_k+2t_k$.\footnote{Strictly speaking, the second sub-phase is not needed. Lemma~\ref{lem:successful-phases} gives the same accuracy for the first balancing pass, whose initial average is $B_k(1-1/n)$. In a successful phase, every node could therefore keep its count $x_v$ from the first sub-phase and output $\rnd\bigl(B_k/(B_k-x_v)\bigr)$. We nevertheless use a separate pass, because we believe the algorithm is easier to understand this way.} The nodes discard the tokens used for the size test. Now only the leader creates $B_k$ new tokens, and all other nodes start with zero.
The nodes execute $\lbc(4k,t_k,B_k)$ again, this time spreading the leader's tokens for $t_k$ steps.
The initial average in this new run is $B_k/n$. At round $T_k+3t_k$, each node $v$ outputs $\rnd(B_k/x_v)$ and terminates. We write $\rnd(z)$ for rounding $z$ to the nearest integer. The error bound for the final pass will ensure that $x_v>0$ and that the ratio lies strictly within $1/2$ of $n$.

\section{Analysis} \label{sec:analysis}

In this section, we will prove our main theorem.
Lemma~\ref{lem:unsuccessful-phases} shows that at most $2k-1$ nodes initially raise no alarm. Thus, if $n\geq2k$, at least one node raises an alarm and all nodes reject the estimate (Observation~\ref{lem:common-decision}).
Using the load-balancing bound in Lemma~\ref{lem:lemma2}, we then establish the accuracy of both balancing passes for $n\leq2k$ and show that a phase succeeds exactly when $n<2k$ (Lemma~\ref{lem:successful-phases}).
We conclude the analysis by proving correctness, the running time, and the bounds on message size and working memory stated in Theorem~\ref{withleader}. We call a phase \emph{unsuccessful} if all nodes reject its estimate, and \emph{successful} if all accept it.

For the analysis, write $x_v(t)$ for the token count at node $v$ at the beginning of round $t$ of a balancing procedure, $N_v(t)$ for its current neighbors, and $d_v(t)=|N_v(t)|$. Time $t$ is measured from the beginning of that procedure. Its update rule is
\begin{equation}\label{eq:discrete-update}
x_v(t+1)=
\begin{cases}
\displaystyle\left\lceil
\frac{(\eta-d_v(t))x_v(t)+\sum_{u\in N_v(t)}x_u(t)}{\eta}
\right\rceil
&\mbox{if}~d_v(t)\leq\eta/2,\\[2ex]
B&\mbox{if}~d_v(t)>\eta/2.
\end{cases}
\end{equation}
Counts always lie in the integer interval $[0,B]$. An average of counts in this interval also lies in it, rounding up cannot exceed its integer endpoint $B$, and a reset sets the count to $B$.
When $k$ is very small, resets can affect the total number of missing tokens. For example, suppose the first graph is a star with the leader at its center and more than $4k$ leaves. The center resets to $B_k$, but each leaf has already received the leader's old count of zero. Each leaf ends the round short of $B_k$ by $B_k/(4k)$, which is an integer. The leaves together are now missing more than the initial $B_k$ tokens.\footnote{This effect is not taken into account in the analysis of Methodical Counting~\cite{KowalskiM18,DBLP:journals/jacm/KowalskiM20}. The lemma there that bounds the number of nodes whose potential is at most the alarm threshold argues that executions without resets are the worst case for the total missing potential. The star example shows that this is not true in general.} The next proof shows why it suffices to bound the missing tokens at the $2k$ nodes with the largest shortfalls.
\begin{lemma}[Alarms for Small Estimates]\label{lem:unsuccessful-phases}
In a phase with parameter $k$, at most $2k-1$ nodes raise no alarm, regardless of the duration of \lbc .
\end{lemma}

\nopagebreak[4]
\begin{proof}
We start with an overview of the proof. 
We count \emph{negative tokens}, i.e., tokens missing from the cap $B_k$. Initially, only the leader holds negative tokens, namely $B_k$ of them, and a node raises an alarm if it holds at most $B_k/(2k)$ negative tokens. Resets of high-degree nodes can increase the total number of negative tokens. We show, however, that the sum of the $2k$ largest negative-token counts never exceeds $B_k$. Hence at most $2k-1$ nodes can hold more than $B_k/(2k)$ negative tokens.  Note that this argument does not use the convergence of load balancing (Lemma~\ref{lem:lemma2}). The bound holds at every time, even when nodes reset.
\medskip

We now give the details. Fix a phase with parameter $k$ and number the balancing rounds of its first sub-phase from $0$. Define the number of \emph{negative tokens} at node $v$ by $\overline{x}_v(t)=B_k-x_v(t).$
A negative token represents one token missing from the cap $B_k$. Initially, the leader has $B_k$ negative tokens and every other node has zero. To compare nodes by their negative-token counts, we sort them at every time $t$. Let $u_{(1)},\ldots,u_{(n)}$ be the nodes ordered such that
\[
\overline{x}_{u_{(1)}}(t)\geq\overline{x}_{u_{(2)}}(t)\geq\cdots\geq\overline{x}_{u_{(n)}}(t),
\]
with ties broken arbitrarily, and write $\overline{x}_{(i)}(t)=\overline{x}_{u_{(i)}}(t)$ for the $i$th largest negative-token count. For $i>n$ we set $\overline{x}_{(i)}(t)=0$.

Define $\overline{X}_{(2k)}(t)=\sum_{i=1}^{2k}\overline{x}_{(i)}(t)$. If more than $2k$ nodes hold negative tokens at time $t$, then $\overline{X}_{(2k)}(t)$ is a truncated sum: it only counts the $2k$ largest entries of the vector $(\overline{x}_v(t))_{v\in V}$ and ignores the negative tokens of all other nodes. We note the following.
\begin{claim*}
For every $t \geq 0$, $\overline{X}_{(2k)}(t+1)\leq\overline{X}_{(2k)}(t)\leq B_k$.
\end{claim*}
\begin{claimproof}
By definition, $\overline{X}_{(2k)}(t+1)$ is the maximum of $\sum_{v\in S}\overline{x}_v(t+1)$ over all sets $S\subseteq V$ with $|S|\leq2k$. A node with $d_v(t)>2k$ resets its token count to $B_k$, so its new negative-token count is zero, and removing it from $S$ does not decrease the sum. It therefore suffices to bound $\sum_{v\in S}\overline{x}_v(t+1)$ for every set $S\subseteq V$ of size $|S|\leq2k$ such that $d_v(t)\leq2k$ for every $v\in S$. Fix such a set $S$. For every node $v$ with $d_v(t)\leq2k$, Equation~\eqref{eq:discrete-update} and the fact that $B_k$ is an integer give
\begin{equation}\label{eq:negative-token-update}
\begin{aligned}
\overline{x}_v(t+1)
&=\left\lfloor\left(1-\frac{d_v(t)}{4k}\right)\overline{x}_v(t)
+\frac1{4k}\sum_{u\in N_v(t)}\overline{x}_u(t)\right\rfloor
\leq\overline{x}_v(t)+\frac1{4k}\sum_{u\in N_v(t)}\bigl(\overline{x}_u(t)-\overline{x}_v(t)\bigr).
\end{aligned}
\end{equation}
Summing over $S$, contributions along edges inside $S$ cancel by undirectedness. Collecting the coefficient of each node's count yields
\begin{align}
\sum_{v\in S}\overline{x}_v(t+1)
&\leq\sum_{v\in S}\overline{x}_v(t)
+\frac1{4k}\sum_{v\in S}\sum_{u\in N_v(t)}
\bigl(\overline{x}_u(t)-\overline{x}_v(t)\bigr)\\
&=\sum_{v\in S}\overline{x}_v(t)
+\frac1{4k}\sum_{\substack{v\in S,\ u\notin S\\\{u,v\}\in E(t)}}
\bigl(\overline{x}_u(t)-\overline{x}_v(t)\bigr)\notag\\
&=\sum_{v\in S}\overline{x}_v(t)
-\frac1{4k}\sum_{v\in S}|N_v(t)\setminus S|\cdot\overline{x}_v(t)
+\frac1{4k}\sum_{u\notin S}|N_u(t)\cap S|\cdot\overline{x}_u(t)\notag\\
&=\sum_{v\in S}\left(1-\frac{|N_v(t)\setminus S|}{4k}\right)\cdot\overline{x}_v(t)
+\sum_{u\notin S}\frac{|N_u(t)\cap S|}{4k}\cdot\overline{x}_u(t).\label{eq:negative-token-set-bound}
\end{align}
The right-hand side of~\eqref{eq:negative-token-set-bound} assigns a coefficient to every node: nodes in $S$ get the coefficient of the first sum, and nodes outside $S$ that of the second sum. We now rewrite it in terms of the globally ordered counts. Recall that $u_{(i)}$ is the node with the $i$th largest negative-token count at time $t$ and $\overline{x}_{(i)}(t)=\overline{x}_{u_{(i)}}(t)$. Writing $a_i$ for the coefficient of node $u_{(i)}$, we obtain
\[
\sum_{v\in S}\overline{x}_v(t+1)\leq\sum_{i=1}^{n}a_i\cdot\overline{x}_{(i)}(t),
\qquad\text{where}\qquad
a_i=
\begin{cases}
1-\dfrac{|N_{u_{(i)}}(t)\setminus S|}{4k},&u_{(i)}\in S,\\[6pt]
\dfrac{|N_{u_{(i)}}(t)\cap S|}{4k},&u_{(i)}\notin S.
\end{cases}
\]
For $u_{(i)}\in S$, the degree bound gives $1/2\leq a_i\leq1$. For $u_{(i)}\notin S$, we have $0\leq a_i\leq|S|/(4k)\leq1/2$. Moreover, summing the definitions gives
\begin{align*}
\sum_{i=1}^{n}a_i
&=\sum_{v\in S}\left(1-\frac{|N_v(t)\setminus S|}{4k}\right)
+\sum_{u\notin S}\frac{|N_u(t)\cap S|}{4k}\\
&=|S|-\frac1{4k}\sum_{v\in S}|N_v(t)\setminus S|
+\frac1{4k}\sum_{u\notin S}|N_u(t)\cap S|
=|S|.
\end{align*}
The last equality follows from
\[
\sum_{v\in S}|N_v(t)\setminus S|
=\sum_{u\notin S}|N_u(t)\cap S|.
\]
Both sums count exactly the same crossing edges once: the first counts them at their endpoint inside $S$, and the second at their endpoint outside $S$. Thus, their negative and positive contributions cancel. Consequently, we have $0\leq a_i\leq1$
and $\sum_{i=1}^{n}a_i=|S|\leq2k$.
Since the counts are nonnegative and ordered decreasingly, the weighted sum over weights in $[0,1]$ with total at most $2k$ is maximized by assigning weight $1$ to the largest $2k$ counts and $0$ to all others. Hence,
\[
\overline{X}_{(2k)}(t+1)
=\max_{\substack{S\subseteq V\\|S|\leq2k}}\sum_{v\in S}\overline{x}_v(t+1)
\leq \max_{\substack{a_i \in [0,1]\\\sum a_i \leq2k}} \sum_{i=1}^{n}a_i\cdot\overline{x}_{(i)}(t)
\leq\sum_{i=1}^{2k}\overline{x}_{(i)}(t)
=\overline{X}_{(2k)}(t).
\]
This proves the claim.
\end{claimproof}

\noindent Suppose that the first balancing pass ends after $t$ rounds. A node $v$ that raises no alarm has $x_v(t)<B_k-B_k/(2k)$ and hence $\overline{x}_v(t)>B_k/(2k)$. If at least $2k$ nodes raised no alarm, then the $2k$ largest negative-token counts would satisfy
\[
\overline{X}_{(2k)}(t)
=\sum_{i=1}^{2k}\overline{x}_{(i)}(t)
>2k\cdot\frac{B_k}{2k}=B_k.
\]
This contradicts the claim. Thus at most $2k-1$ nodes raise no alarm.
\end{proof}

We can now bound the time needed to spread an alarm to all nodes.
\begin{observation}[Common Phase Decision]\label{lem:common-decision}
If $n\geq2k$, then all nodes raised or received an alarm within $(2k-1)\mathcal{T}$ broadcast rounds and reject the estimate when the broadcast ends.
\end{observation}
\begin{proof}
By Lemma~\ref{lem:unsuccessful-phases}, the number $a$ of nodes that initially lack an alarm satisfies $a\leq2k-1<n$. Hence at least one node holds an alarm. Consider a block of $\mathcal{T}$ broadcast rounds. Let $S$ be the set of nodes holding an alarm at the start of the block. If $S \neq V$, by $\mathcal{T}$-connectivity, an edge crosses from $S$ to $V\setminus S$ during the block. The endpoint in $S$ forwards its alarm, so by the end of the block at least one more node holds an alarm. Thus $a\mathcal{T}\leq(2k-1)\mathcal{T}\leq t_k$ rounds suffice.
\end{proof}

We next show that a sufficiently large estimate is accepted and that its final balancing pass gives an accurate count. Both arguments use the following bound for the unrounded process. We write $\lVert p\rVert=(\sum_v p_v^2)^{1/2}$ for the Euclidean norm.
\begin{lemma}[Load Balancing on $\mathcal{T}$-connected Graphs]
\label{lem:lemma2}
Let $\mathcal{G}=(G(t))_{t\geq0}$ be a $\mathcal{T}$-connected sequence of undirected simple graphs on the same set of $n$ nodes. Fix a phase parameter $k\geq2$ and suppose that $d_v(t)\leq2k$ for every node $v$ and round $t$. Let $p(t)$ be the load vector after $t$ rounds of the unrounded averaging process used by $\lbc$ with parameter $4k$, starting from an arbitrary $p(0)\in\mathbb{R}^n$, and let $\overline{p}=\frac1n\sum_{v\in V}p_v(0)$ be its initial average. Write $\vec{\overline{p}}=(\overline p,\ldots,\overline p)$ for the balanced load vector with this average. Then, for every $t\geq0$,
\[
\bigl\lVert p(t+\mathcal{T})-\vec{\overline{p}}\bigr\rVert
\leq\left(1-\frac1{16kn^2}\right)\bigl\lVert p(t)-\vec{\overline{p}}\bigr\rVert.
\]
\end{lemma}
\begin{proof}
Fix a starting round $t$. In each unrounded update every neighbor has weight $1/(4k)$, and the node itself has weight $1-d_v/(4k)\geq1/2$. The weights sum to one at each node. Since the graph is undirected and both ends of an edge use the same weight, the averaging matrix is symmetric. Its columns therefore also sum to one, so the mean $\overline p$ is preserved. Every positive matrix entry is at least $\alpha=1/(4k)$.

Write $V(s)=\sum_v(p_v(s)-\overline p)^2$ for the sum of squared deviations from this mean. Lemma~9 of Nedi{\'c} et al.~\cite{NedicOOT09} bounds the decrease in $V$ over a block of rounds for doubly stochastic matrices with a positive diagonal and minimum positive entry at least $\alpha$. Its connectivity condition holds here: starting at $t$, every block of $\mathcal{T}$ rounds contains an edge across each nontrivial cut. Applying their bound to the first such block gives
\[
 V(t+\mathcal{T})\leq\left(1-\frac{\alpha}{2n^2}\right)V(t)
 =\left(1-\frac{1}{8kn^2}\right)V(t).
\]
If $V(t)=0$, every node already holds the mean and the inequality is immediate, including for $n=1$. Otherwise take square roots. Since $\sqrt{1-a}\leq1-a/2$ for $0\leq a\leq1$ and $\sqrt{V(s)}=\lVert p(s)-\vec{\overline{p}}\rVert$, we obtain the stated factor $1-1/(16kn^2)$.
\end{proof}

\begin{lemma}[Accuracy and Successful Phases]\label{lem:successful-phases}
A phase with parameter $k$ is successful if and only if $n<2k$. Moreover, suppose $n\leq2k$ and initialize $\lbc(4k,t_k,B_k)$ in either of the two ways used by the protocol. If $\mu$ is the initial average token count, then after $t_k$ rounds every node $v$ satisfies
\begin{equation}\label{eq:token-accuracy}
|x_v(t_k)-\mu|<\frac{B_k}{16k^2}.
\end{equation}
\end{lemma}
\nopagebreak[4]
\begin{proof}
Suppose first that $n\leq2k$ and consider either initialization. Every degree is then at most $n-1<2k$, so no node resets. Let $z_v(t)$ be the count at node $v$ in the unrounded process with the same initialization. For this comparison we use the graph sequence actually chosen in the execution of the rounded protocol, even if the adversary chooses graphs adaptively. We now bound the difference between the two processes. Let $W(t)$ be the averaging matrix of round $t$, so that $z(t+1)=W(t)\cdot z(t)$, where $z(t)=(z_v(t))_{v\in V}$. The rounded process uses the same matrix and then rounds up, so $x(t+1)=W(t)\cdot x(t)+r(t)$, where $r_v(t)\in[0,1)$ is the amount added by rounding at node $v$. Hence the difference $e(t)=x(t)-z(t)$ satisfies
\[
e(0)=0\qquad\text{and}\qquad e(t+1)=W(t)\cdot e(t)+r(t).
\]
The entries of $W(t)$ are nonnegative and every row sums to one, so every entry of $W(t)\cdot e(t)$ is a weighted average of the entries of $e(t)$. Thus $e(1)=r(0)$ has all entries in $[0,1)$, and if all entries of $e(t)$ lie in $[0,t)$, then all entries of $W(t)\cdot e(t)$ lie in $[0,t)$ and all entries of $e(t+1)$ lie in $[0,t+1)$. By induction,
\[
0\leq x_v(t)-z_v(t)<t\qquad(t\geq1).
\]
In words, rounding up adds less than one token per round to the count of every node.
Let $\mu$ be the initial average count, i.e., $\mu=\frac1n\sum_{v\in V}z_v(0)$, and let $\vec{\mu}=(\mu,\ldots,\mu)$ be the balanced load vector with this average. Every unrounded averaging matrix is doubly stochastic, so this average remains $\mu$ in every round. Since every degree is below $2k$, these matrices have weight $1/(4k)$ on each edge and diagonal entries $1-d_v(t)/(4k)\geq1/2$. Under $\mathcal{T}$-connectivity, Lemma~\ref{lem:lemma2} gives the bound over $\mathcal{T}$ rounds
\[
\lVert z(t+\mathcal{T})-\vec{\mu}\rVert
\leq\left(1-\frac1{16kn^2}\right)
     \lVert z(t)-\vec{\mu}\rVert.
\]
Thus the Euclidean distance between $z(t)$ and the balanced vector $\vec{\mu}$ shrinks by a factor $1-1/(16kn^2)$ in every block of $\mathcal{T}$ rounds.
To apply this bound, we need the initial distance $\lVert z(0)-\vec{\mu}\rVert$. For the initialization with tokens only at the leader, we have $\mu=B_k/n$, so the leader's deviation from the average is $B_k-B_k/n=B_k(1-1/n)$, and each of the other $n-1$ nodes has deviation $0-B_k/n=-B_k/n$. For the initialization used for the size test, $\mu=B_k(1-1/n)$, and these deviations have the opposite signs. Since the squared Euclidean norm is the sum of the squared deviations, in either case
\[
\lVert z(0)-\vec{\mu}\rVert^2
=\underbrace{B_k^2\left(1-\frac1n\right)^2}_{\text{leader}}
+\underbrace{(n-1)\cdot\frac{B_k^2}{n^2}}_{\text{other nodes}}
=B_k^2\left(1-\frac2n+\frac1{n^2}+\frac1n-\frac1{n^2}\right)
=B_k^2\left(1-\frac1n\right).
\]
Taking square roots gives $\lVert z(0)-\vec{\mu}\rVert=B_k\sqrt{1-1/n}\leq B_k$.
We now iterate this bound over $t_k/\mathcal{T}$ blocks, an integer since $k$ is a power of two and $\clb,\mathcal{T}$ are integers. A single coordinate's deviation is at most the Euclidean norm of the deviation vector. Using also $1-a\leq e^{-a}$, $n\leq2k$, and the definition of $t_k$, we obtain
\begin{align*}
|z_v(t_k)-\mu|
&\leq\lVert z(t_k)-\vec{\mu}\rVert
 \leq\left(1-\frac1{16kn^2}\right)^{t_k/\mathcal{T}}\cdot
      \lVert z(0)-\vec{\mu}\rVert\\
&\leq B_k\cdot\left(1-\frac1{16kn^2}\right)^{t_k/\mathcal{T}}
 \leq B_k\cdot\exp\left(-\frac{t_k}{16\mathcal{T}kn^2}\right)
 \leq B_k\cdot\exp\left(-\frac{t_k}{64\mathcal{T}k^3}\right)\\
&\leq B_k\cdot\exp\left(-\frac{\clb}{8}\log_2(2k)\right)
\leq B_k\cdot\exp\bigl(-4\ln(2k)\bigr)
 =\frac{B_k}{(2k)^4}<\frac{B_k}{32k^2}.
\end{align*}
The bounds above use $16kn^2\leq64k^3$ and $t_k\geq8\clb\mathcal{T} k^3\log_2(2k)$. The last line uses $\clb\geq32$ and $\log_2(2k)\geq\ln(2k)$. Its final inequality holds for every candidate $k\geq2$.

It remains to account for rounding. As $k$ is a power of two and $\clb,\mathcal{T}$ are integers, the ceiling in~\eqref{eq:balancing-time} does not change its argument. Moreover, $\log_2(2k)\leq k$, so the accumulated rounding error satisfies
\[
\frac{t_k}{B_k}=\frac{8\clb\mathcal{T}k^3\log_2(2k)}{256\clb\mathcal{T}k^6}=\frac{\log_2(2k)}{32k^3}\leq\frac1{32k^2}.
\]
The triangle inequality now combines the rounding error and the deviation of the unrounded process from the mean. In either initialization,
\[
|x_v(t_k)-\mu|
\leq |x_v(t_k)-z_v(t_k)|+|z_v(t_k)-\mu|
< t_k+\frac{B_k}{32k^2}\leq\frac{B_k}{32k^2}+\frac{B_k}{32k^2}=\frac{B_k}{16k^2}.
\]
Here the first term uses $0\leq x_v(t_k)-z_v(t_k)<t_k$, the second term uses the bound on $|z_v(t_k)-\mu|$ derived above, and the last inequality uses $t_k\leq B_k/(32k^2)$, which is the bound on the rounding error shown above.
This proves~\eqref{eq:token-accuracy}.

We now apply the bound to the size test, for which $\mu=B_k(1-1/n)$. First suppose $k\geq n$. Then
\[
x_v(t_k)<B_k\cdot\left(1-\frac1n\right)+\frac{B_k}{16k^2}
\leq B_k\cdot\left(1-\frac1k\right)+\frac{B_k}{16k^2}<B_k-\frac{B_k}{2k}.
\]
No node raises an alarm in this case.

Now suppose $k<n<2k$. The alarm threshold still lies above $\mu$, and the gap is smallest when $n=2k-1$. More precisely,
\[
\left(B_k-\frac{B_k}{2k}\right)-\mu
=\frac{B_k(2k-n)}{2kn}
\geq\frac{B_k}{2k(2k-1)}
>\frac{B_k}{16k^2}.
\]
By~\eqref{eq:token-accuracy}, even a node whose load is above $\mu$ remains strictly below the threshold. Thus all nodes accept whenever $n<2k$.

Conversely, if $n\geq2k$, then all nodes reject by Observation~\ref{lem:common-decision}.
\end{proof}

We are now ready to prove our main theorem.
We establish correctness, the running time, and the bounds on message size and working memory.

\begin{proof}[Proof of Theorem~\ref{withleader}]
All nodes start at $T_2=0$. By Observation~\ref{lem:common-decision} they reject each estimate $k \leq n/2$. Let $k$ be their first successful estimate. By Lemma~\ref{lem:successful-phases}, it is the first value in $2,4,8,\ldots$ for which $n<2k$. For $n\geq2$, this is the unique power of two satisfying $k\leq n<2k$. For $n=1$, the first phase succeeds with $k=2$. Thus $n<2k$ and $k\leq2n$ in every case. At the start of its second sub-phase, the leader creates $B_k$ tokens and every other node has zero. The initial average is therefore $B_k/n$.

We follow the load-balancing counting argument of~\cite{BerenbrinkEtAlDISC26}. We first bound each node's token count around the initial average, and then bound the ratio used for its output. Here the error includes the tokens created by upward rounding. Since $n\leq2k$, Equation~\eqref{eq:token-accuracy} gives
\[
\left|x_v(t_k)-\frac{B_k}{n}\right|
<\frac{B_k}{16k^2}\leq\frac{B_k}{4n^2}.
\]
In particular, every final count is positive. Taking reciprocals of the two bounds on $x_v(t_k)$ gives
\begin{align*}
\frac{B_k}{x_v(t_k)}
&>\frac{B_k}{B_k/n+B_k/(4n^2)}
=n-\frac{n}{4n+1}>n-\frac12,\\
\frac{B_k}{x_v(t_k)}
&<\frac{B_k}{B_k/n-B_k/(4n^2)}
=n+\frac{n}{4n-1}<n+\frac12.
\end{align*}
Thus, rounding $B_k/x_v(t_k)$ to the closest integer returns $n$ at every node, and all nodes terminate together.

Since the ceiling in~\eqref{eq:balancing-time} does not change its argument, we have $t_{2^j}=8\clb\,\mathcal{T}\,2^{3j}(j+1)$. Each phase, including the successful phase, lasts $3t_k$ rounds. Since $\sum_{j=1}^{\log_2 k}2^{3j}=(8k^3-8)/7\leq2k^3$,
\begin{align*}
T_k+3t_k&=3\sum_{j=1}^{\log_2 k}t_{2^j}
=\mathcal{T}\cdot24\clb\sum_{j=1}^{\log_2 k}2^{3j}(j+1)
\leq\mathcal{T}\cdot 24\clb\log_2(2k)\sum_{j=1}^{\log_2 k}2^{3j}\\
&\leq\mathcal{T}\cdot 48\clb\,k^3\log_2(2k)
\leq\mathcal{T}\cdot 384\clb\,n^3\log_2(4n)
=O(\mathcal{T}\cdot n^3\log n).
\end{align*}
This proves the stated runtime.

It remains to bound message size and working memory. As shown above, every reached phase satisfies $k\leq2n$. At the start of each execution of $\lbc$, each token count is $0$ or $B_k$. Averaging and upward rounding preserve the integer interval $[0,B_k]$, and resets set the count to $B_k$.
Thus, each message sent by $\lbc$ contains a single integer in $\{0,\ldots,B_k\}$, requiring at most
\[
\left\lceil\log_2(B_k+1)\right\rceil
\leq\left\lceil\log_2\bigl(256\clb\mathcal{T}(2n)^6+1\bigr)\right\rceil
=O(\log n+\log\mathcal{T})
\]
bits, since $\clb$ is fixed. A message sent by $\bc$ contains only one alarm bit. A constant number of additional bits suffices to distinguish message types, so every message has size $O(\log n+\log\mathcal{T})$. A single-node network sends no messages.

Listing~\ref{alg:LoadBalanceCont} processes the incoming counts one at a time. The node keeps its old count, the number $m$ of messages seen so far (capped at $2k+1$), and the sum $s$ of the first at most $2k$ counts. If it sees a $(2k+1)$st message, it already knows that it must reset to $B_k$ and can discard the sum. Otherwise the numerator of its update is at most $4kB_k$, so both the sum and the division with upward rounding fit in $O(\log k+\log\mathcal{T})$ bits. During the alarm broadcast it only needs the disjunction of the incoming bits.

The node also stores $k$, $\mathcal{T}$, the phase parameters, and a constant number of flags and counters. The largest round number in the phase is $O(\mathcal{T}k^3\log(2k))$ by~\eqref{eq:phase-start}. Since $k$ is a power of two, $\log_2(2k)$ is an integer and the parameters can be computed with integer arithmetic within the same space bound. Comparing $2kx_v$ with $(2k-1)B_k$ implements the alarm threshold exactly. In the final pass, integer division of $B_k$ by $x_v$ gives a quotient and remainder from which the nearest integer is obtained. All of these values fit in $O(\log n+\log\mathcal{T})$ bits because $k\leq2n$.
\end{proof}

\begin{remark}[Known balancing times]\label{rem:known-balancing-time}
Suppose that, for each estimate $k$, all nodes can compute the same number of rounds $L_k$. For estimates with $n<2k$, assume that $|x_v(L_k)-\mu|<B_k/(16k^2)$ holds at every node $v$ for both initializations and every starting round, where $\mu$ is the initial average. If $L$ is an upper bound on $L_k$ over all estimates tried, then \compn can be adapted to terminate in $O(L\log n+n\mathcal{T})$ rounds.
\end{remark}

Let $a_k=2k\mathcal{T}$ and $r_k=\min\{L_k,t_k\}$. The nodes use $r_k$ rounds for each balancing pass and for the wait after rejection. They reserve $a_k$ rounds for the alarm broadcast. Each phase therefore lasts $2r_k+a_k$ rounds.

If $n\geq2k$, Lemma~\ref{lem:unsuccessful-phases} bounds the number of nodes that initially lack an alarm by $2k-1$, regardless of the duration of the first pass. By Observation~\ref{lem:common-decision}, all nodes reject the estimate by the end of the broadcast.

If $n<2k$, the required accuracy of \eqref{eq:token-accuracy} holds after $\min\{L_k,t_k\}$ rounds by the hypothesis (or Lemma~\ref{lem:successful-phases}). 
Thus, no node resets and all nodes accept the estimate after the first pass and all nodes successfully compute $n$ after the second, as in the proof of Theorem~\ref{withleader}.

For the convergence time, summing the phase lengths gives
\begin{align*}
  \sum_{i=1}^{\log n}(2r_{2^i}+a_{2^i})
  \leq 2L\log n+6\mathcal{T}\sum_{i=1}^{\log n} 2^i
  = O(L\log n+n\mathcal{T}).    
\end{align*}
In Lemma~\ref{lem:counting-conductance}, a known lower bound on conductance lets us estimate each $L_k$ separately.

\section{Conclusions}\label{sec:conclusions}

We presented \compn, a simple deterministic protocol to determine $n$ in an anonymous dynamic network with leader in $O(\mathcal{T}\cdot n^3 \log n)$. In a $\mathcal{T}$-connected graph, the protocol requires a message and working memory size of $O(\log n + \log \mathcal{T})$. For $\mathcal{T} \in O(n^c)$ it matches the message complexity of the state-of-the-art protocol from \cite{DiLunaV25}. 
It is slower by a factor of $O(\log n)$ but uses exponentially less working memory compared to \cite{DiLunaV25}. 

For $\mathcal{T}=1$, two changes account for the speedup over Methodical Counting. To obtain their $O(n^5\log^2 n)$ round bound, Kowalski and Mosteiro~\cite[Theorem~6]{KowalskiM18} choose $\epsilon=\log_k 2$ for each candidate $k$, so $k^{1+\epsilon}=2k$. They test $k=2,3,\ldots,n$ in order. For each candidate, the leader collects load over $\Theta(k\log k)$ balancing phases to decide whether $k=n$.
In \compn however, the nodes only test whether $n<2k$. This allows them to double $k$ after each rejection, so they try only $O(\log n)$ estimates. Each test takes one balancing pass and one alarm broadcast. After the first successful test, a second balancing pass lets every node recover $n$ locally.

\medskip

\noindent \textbf{AI Statement} 
The protocol, underlying ideas, and proof strategy and structure were developed by the authors. We used OpenAI’s GPT-6 through Codex to assist with mathematical details and calculations, checking arguments, literature searches and comparisons, and wording and presentation. The authors decided which suggestions to incorporate and take full responsibility for the manuscript, including its results, proofs, and references.

\bibliographystyle{plainurl}
\bibliography{references}

\appendix

\section{Load Balancing with Known Conductance}\label{sec:conductance}

\begin{lemma}[Load Balancing on Graphs of Bounded Conductance]
\label{lem:conductance}
Let $\mathcal{G}=(G(t))_{t\geq0}$ be a sequence of connected
undirected simple graphs on the same set of $n\geq2$ vertices.
Fix $k\geq2$ and suppose that $d_v(t)\leq2k$ for every vertex
$v$ and round $t$. Assume that every graph $G(t)$ has conductance
at least $\phi>0$, where
\[
\phi(G(t))
=
\min_{\varnothing\neq S\subsetneq V}
\frac{|E(t)(S,V\setminus S)|}
     {\min\{\operatorname{vol}_t(S),
             \operatorname{vol}_t(V\setminus S)\}},
\qquad
\operatorname{vol}_t(S)=\sum_{v\in S}d_v(t).
\]
Starting from an arbitrary $p(0)\in\mathbb{R}^n$, let $p(t)$ be the load vector after $t$ rounds of the unrounded averaging process used by $\lbc$ with parameter $4k$. Let $\overline{p}=\frac1n\sum_{v\in V}p_v(0)$ be the initial average and write $\vec{\overline{p}}=(\overline{p},\ldots,\overline{p})$. Then for every integer $t\geq0$,
\begin{align*}
\|p(t)-\vec{\overline{p}}\|_2
&\leq
\left(1-\frac{\phi^2}{8k}\right)^t
\|p(0)-\vec{\overline{p}}\|_2.
\end{align*}
\end{lemma}

\begin{proof}
Write $p(t)$ as a row vector and let $A(t)$ be the averaging matrix in round $t$, so that $p(t+1)=p(t)A(t)$. The matrix $A(t)$ has weight $1/(4k)$ on each edge, diagonal entry
$1-d_v(t)/(4k)$ at vertex $v$, and zero elsewhere.
Each $A(t)$ is symmetric, doubly stochastic, and has diagonal
entries at least $1/2$. Consequently, the mean is preserved
and all eigenvalues of $A(t)$ are nonnegative.
Since $p(t)-\vec{\overline{p}}$ is orthogonal to
$\mathds{1}$, we obtain
\begin{align*}
\|p(t+1)-\vec{\overline{p}}\|_2
=
\|p(t)A(t)-\vec{\overline{p}}A(t)\|_2
=
\|(p(t)-\vec{\overline{p}})A(t)\|_2
\leq
\lambda_2(A(t))\,
\|p(t)-\vec{\overline{p}}\|_2,
\end{align*}
where $\lambda_2(A(t))$ is the second-largest eigenvalue.

Let $L(t)$ be the combinatorial Laplacian of $G(t)$:
its diagonal entry at vertex $v$ is $d_v(t)$, its entry
between adjacent vertices is $-1$, and all other entries
are zero. Thus,
\[
A(t)=I-\frac{L(t)}{4k}.
\]
Let $D(t)$ be the degree matrix, which has the vertex degrees
on its diagonal and zeros in all off-diagonal positions.
The normalized Laplacian is
\[
\mathcal{L}(t)=D(t)^{-1/2}L(t)D(t)^{-1/2}.
\]
Here $D(t)^{-1/2}$ has diagonal entry $1/\sqrt{d_v(t)}$
at vertex $v$. These entries are defined because every
vertex has positive degree. For both Laplacians, eigenvalues
are ordered increasingly.

Cheeger's inequality~\cite[Theorem~2.2]{Chung1997} gives
\[
\lambda_2(\mathcal{L}(t))
\geq \frac{\phi(G(t))^2}{2}.
\]
Since every vertex has degree at least one, the Laplacian
eigenvalue comparison~\cite[Theorem~4]{Butler2008} gives
\[
\lambda_2(L(t))
\geq \lambda_2(\mathcal{L}(t)).
\]
Combining these inequalities with $\phi(G(t))\geq\phi$ yields
\[
\lambda_2(A(t))
=
1-\frac{\lambda_2(L(t))}{4k}
\leq
1-\frac{\phi^2}{8k}.
\]
Applying the resulting contraction in each of the first $t$ rounds proves the lemma.
\end{proof}

\begin{lemma}[Counting with a Known Conductance Bound]\label{lem:counting-conductance}
Let $\mathcal{G}=(G(t))_{t\geq0}$ be a sequence of connected undirected simple graphs on the same set of $n\geq2$ nodes with a unique leader. Suppose that all nodes know a common lower bound $\phi>0$ on the conductance of every $G(t)$. Then a variant of \compn outputs $n$ at every node and terminates within $O(n\phi^{-2}\log n)$ rounds.
\end{lemma}
\begin{proof}
For each estimate $k$, the nodes use $\phi$ to set the duration $r_k$ of each balancing pass and the wait after rejection. They reserve $2k$ rounds for the alarm broadcast.
We take $\mathcal{T}=1$ and set
\[
  L_k=\min\bigl\{t_k,\,\lceil 32k\phi^{-2}\log_2(2k)\rceil\bigr\}
  \qquad\text{and}\qquad r_k=L_k+2k.
\]
If $n\geq2k$, all nodes hold an alarm within $2k-1$ rounds by Observation~\ref{lem:common-decision} and reject the estimate.

Suppose now that $n<2k$. Every degree is at most $n-1<2k$, so no node resets. We first show that for either initialization and any starting round, every node $v$ satisfies $|x_v(L_k)-\mu|<B_k/(16k^2)$, where $\mu$ is the initial average. If $L_k=t_k$, this follows from Lemma~\ref{lem:successful-phases}. Otherwise, let $z(t)$ be the unrounded load vector with the same initial counts on the graph sequence realized by the rounded execution. As in the proof of Lemma~\ref{lem:successful-phases}, the initial distance from $\vec{\mu}=(\mu,\ldots,\mu)$ is at most $B_k$. Since $\phi^2 L_k/(8k)\geq4\log_2(2k)\geq4\ln(2k)$, Lemma~\ref{lem:conductance} gives
\[
  |z_v(L_k)-\mu|
  \leq B_k\exp\left(-\frac{\phi^2 L_k}{8k}\right)
  \leq \frac{B_k}{(2k)^4}
  < \frac{B_k}{32k^2}.
\]
The rounding estimate in the proof of Lemma~\ref{lem:successful-phases} gives
\[
  0\leq x_v(L_k)-z_v(L_k)<L_k\leq t_k\leq\frac{B_k}{32k^2}.
\]
Adding the two errors proves the desired bound at time $L_k$.

The bound persists for the additional $2k$ rounds. Each node rounds a weighted average up to an integer, so its new count lies between the current minimum and maximum counts, both of which are integers. Thus the same accuracy holds at time $r_k$. By the threshold calculation in Lemma~\ref{lem:successful-phases}, no node raises an alarm in the first pass. The second pass gives every node the exact count by the rounding argument in the proof of Theorem~\ref{withleader}.

Let $\mathcal{K}=\{2,4,\ldots,K\}$ be the estimates tried. The first accepted estimate $K$ satisfies $K\leq n<2K$. Since the estimates double, $\sum_{k\in\mathcal{K}}k<2K$. Using $\lceil x\rceil\leq x+1$ and $k\geq2$, we bound the total number of rounds by
\[
  \sum_{k\in\mathcal{K}}(2r_k+2k)
  \leq \bigl(64\phi^{-2}\log_2(2K)+7\bigr)\sum_{k\in\mathcal{K}}k
  < 2K\bigl(64\phi^{-2}\log_2(2K)+7\bigr).
\]
Since $K\leq n$ and $0<\phi\leq1$, this is $O(n\phi^{-2}\log n)$.
\end{proof} 

\end{document}